%% file: main.tex
\documentclass[aps,prl,twocolumn,superscriptaddress,amsmath,amssymb,floatfix,svgnames,nolongbibliography]{revtex4-2}

\usepackage{bbold}
\usepackage{graphicx}
\usepackage{tikz}
\usetikzlibrary{shapes.geometric,arrows,matrix,calc,scopes,decorations.markings,intersections,arrows.meta,decorations.pathreplacing,angles,quotes,patterns,decorations.pathmorphing}
\usepackage{ifthen}
\usepackage{braket}
\usepackage{xcolor}
\usepackage[defaultcolor=blue]{changes}
\usepackage{blkarray} 
\usepackage[colorlinks,allcolors=RoyalBlue]{hyperref}
\usepackage[capitalise]{cleveref}

\makeatletter
\renewcommand*{\bibinfo}[2]{\def\@tempa{#1}\def\@tempb{title}\ifx\@tempa\@tempb\else#2\fi}
\makeatother

\newcommand{\figinc}[2]{\IfFileExists{#2}{\includegraphics[width=#1]{#2}}{\fbox{\parbox{#1}{\centering\vspace{3em}%
\texttt{\detokenize{#2}}\par in preparation\vspace{3em}}}}}
\newcommand{\dd}{\mathrm{d}}
\newcommand{\tr}{\operatorname{Tr}}
\newcommand{\AL}{A_L}
\newcommand{\ALp}{A_L^{\perp}}
\newcommand{\As}{A_s}
\newcommand{\sym}{\operatorname{sym}}

\allowdisplaybreaks

\input{tikz}

\begin{document}

\title{Newton standing on the shoulders of DMRG: \\ quadratically convergent tensor network algorithms}

\author{Lander Burgelman}
\affiliation{Department of Physics and Astronomy, Ghent University, Krijgslaan 299, 9000 Gent, Belgium}

\author{Luke Hodgkiss}
\affiliation{Department of Applied Mathematics and Theoretical Physics, University of Cambridge, Wilberforce Road, Cambridge, CB3 0WA, United Kingdom}

\author{Michael P. Zaletel}
\affiliation{Department of Physics, University of California, Berkeley, CA 94720, USA}
\affiliation{Material Science Division, Lawrence Berkeley National Laboratory, Berkeley, CA 94720, USA}

\author{Jutho Haegeman}
\affiliation{Department of Physics and Astronomy, Ghent University, Krijgslaan 299, 9000 Gent, Belgium}

\author{Frank Verstraete}
\affiliation{Department of Physics and Astronomy, Ghent University, Krijgslaan 299, 9000 Gent, Belgium}
\affiliation{Department of Applied Mathematics and Theoretical Physics, University of Cambridge, Wilberforce Road, Cambridge, CB3 0WA, United Kingdom}

\date{\today}

\begin{abstract}
We construct a quadratically convergent algorithm for contracting two-dimensional tensor networks. At the heart of our method lies a natural fixed-point condition that characterizes the optimal boundary MPS approximation to the leading eigenvector of the transfer matrix, which we solve directly with Newton's method rather than a variational optimization.
Its quadratic convergence leads to a fundamental speed-up when starting from a partially converged starting point compared to other algorithms such as iDMRG, VUMPS, CTMRG and Riemannian optimization.
Our variant converges the full variational wavefunction to machine precision, yielding the same precision for energies as for all other observables.
The main technical tool is the construction of a preconditioner that resolves two natural scales which set the convergence of the optimization problem: the inverse correlation length, and the gap between the smallest kept Schmidt coefficient and the largest discarded one.
\end{abstract}

\maketitle

\paragraph{Introduction.}
Matrix product states (MPS) yield exponentially compressed representations of ground states of one-dimensional quantum
systems and of the leading eigenvectors of transfer matrices of two-dimensional partition functions and path
integrals~\cite{White1992,Schollwock2011,Haegeman2017}. Contracting an infinite two-dimensional tensor network amounts to
finding this boundary MPS, and the same problem is the computational bottleneck in the optimization of projected entangled-pair states (PEPS)~\cite{Verstraete2004}, whose energies and gradients are evaluated with a boundary MPS of bond
dimension~$\chi$~\cite{Vanderstraeten2016,Corboz2016,Liao2019,Burgelman2026}. Since the invention of DMRG~\cite{White1992}, the boundary
MPS has been found by some form of fixed-point iteration, either of the power method~\cite{Verstraete2004}, of iDMRG~\cite{McCulloch2008}, of
VUMPS~\cite{ZaunerStauber2018,Fishman2018}, of the corner transfer matrix renormalization group
(CTMRG)~\cite{Nishino1996,Orus2009}, or of the pulling-through equations~\cite{Haegeman2017,Fishman2018,Hodgkiss2026,Woolls2026}.

All these algorithms share one fundamental limitation: they converge linearly.
Close to the solution, the error contracts by a constant factor $r<1$ per iteration, and two independent scales cause slow convergence.
The first is the correlation length $\xi$, which drives $r\to1$ precisely where the physics is the most interesting: near criticality, where the correlation length diverges.
For the critical six-vertex model studied below, the number of CTMRG iterations to a given precision grows roughly linearly with the induced correlation length.
The second is the gap between the smallest kept and the largest discarded Schmidt coefficient, where for iterations at fixed bond dimension the ratio $\sigma_{\chi+1}/\sigma_{\chi}$ can bring $r$ close to one even at short correlation lengths.

The obvious cure is Newton's method, which converges quadratically. The error in consecutive Newton steps evolves as $\epsilon_{n+1}\simeq C\epsilon_n^2$, such that obtaining $k$ significant digits of an observable only takes $O(\log k)$ Newton steps.
Every step requires the solution of a large linear system with a Jacobian of dimension $\sim d\chi^2$, where $d$ is the physical dimension of the partition function transfer matrix.
However, it turns out that this Jacobian inversion is ill-conditioned, rendering straightforward Krylov solvers ineffective~\cite{Hodgkiss2026,Burgelman2026}.
Alternative strategies that avoid this issue using quasi-Newton optimization~\cite{Hauru2021} converge at most superlinearly.
Newton methods were implemented in ~\cite{Woolls2026}, however, it was found that the Newton iteration often does not converge when used right from the start.
Here we show the fix is to hand off to Newton only after a more robust method finds the right basin of attraction. 

\begin{figure*}[t]
\centering
\figinc{\textwidth}{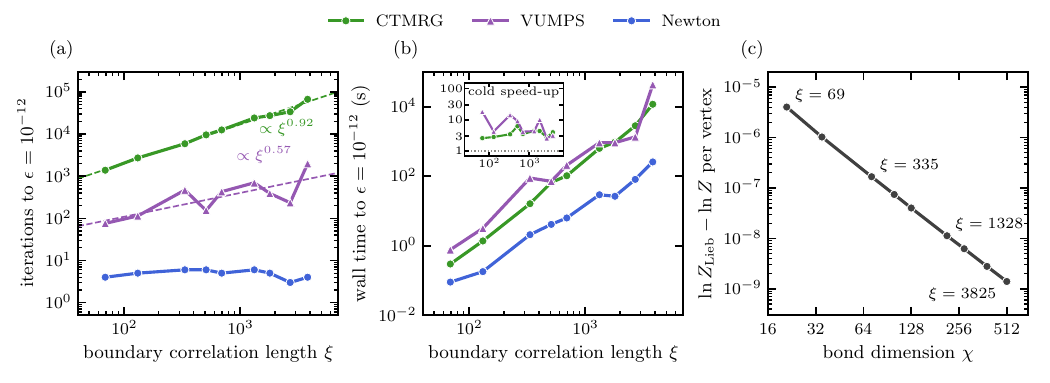}
\caption{Six-vertex model at the ice point, contracted along a ladder of bond dimensions $\chi=21$--$512$, with Newton's method started from a moderately converged CTMRG iterate at every $\chi$. (a) Number of iterations from the hand-over to a residual of \cref{eq:pt_root} of $10^{-12}$, with power-law fits (dashed). (b) Wall time from the hand-over to the same residual. Inset: speed-up of CTMRG followed by Newton over CTMRG and VUMPS alone when every $\chi$ is started from a random state, including the CTMRG iterations before the hand-over. (c) Error of the free energy per vertex with respect to Lieb's exact value~\cite{Lieb1967} at the fixed point, as a function of $\chi$.}
\label{fig:ice}
\end{figure*}

In this Letter we present a Newton algorithm that converges reliably and quadratically.
Rather than iterating a fixed-point map, or minimizing an energy-like objective whose error is only quadratic in the error of the state, it solves the fixed-point equation of the boundary MPS directly.
Its residual then converges quadratically, and every observable, the energy included, converges at the same rate.
We explicitly show that the Jacobian of this equation contains the same two small scales that limit fixed-point methods: the gap of the MPS transfer matrix and the gap between kept and discarded Schmidt values.
We construct a preconditioner that neutralizes both small scales by approximately inverting the two blocks of the Jacobian that carry them.
The resulting Newton pulling-through algorithm is, to our knowledge, the first quadratically convergent algorithm for contracting infinite two-dimensional tensor networks.
This is illustrated in \cref{fig:ice}, where the number of Newton steps after the hand-over from CTMRG is only very weakly dependent on the correlation length or bond dimension.

\paragraph{Preconditioned Newton's method.}
The heart of our method consists of the fixed-point equations $F_\alpha(x_i) = 0$ that a fully converged boundary MPS parametrized by $x_i$ satisfies.
Starting from a boundary MPS that is moderately converged with CTMRG or VUMPS, Newton's method converges quadratically to their root through recursion steps $x_i^t \to x_i^{t+1}$, each of which solves the linear problem
\begin{equation}
\label{eq:newton}
F_\alpha(x^t)+\frac{dF_\alpha}{dx_i}(x^t)(x_i^{t+1}-x_i^{t})=0.
\end{equation}
As this is a very large system of equations, it has to be solved in a matrix-free way.
However, the inversion of the Jacobian matrix  $J = \frac{dF_\alpha}{dx_i}$ is very ill-conditioned, so that iterative solvers converge slowly.
This has to be cured by constructing a preconditioner $P$ that can be inverted accurately and cheaply.
Instead of directly solving $J x = b$, we solve the much better conditioned problem $(J P^{-1}) x' = b$, after which the original solution is given by $x= P^{-1} x' $. 
The main technical contribution of this paper is that we identify a suitable preconditioner $P$.
In particular, $P$ captures the two small scales of $J$, so that each Newton step needs only a modest number of Krylov iterations.

\paragraph{Contracting networks with Newton's method.}
Consider an infinite square-lattice tensor network built from a real $C_{4v}$ symmetric tensor $T$ with four legs of dimension $d$.
Here, $T$ can either be the local tensor of a partition function or a double layer PEPS tensor.
The leading eigenvector of its row-to-row transfer matrix is approximated by a uniform MPS of bond dimension $\chi$.
Following Ref.~\cite{Hodgkiss2026}, we parametrize this MPS in terms of a left-isometric tensor $\AL$ and a real symmetric corner matrix $X$, whose fourth power $X^4$ is the right fixed point of the transfer matrix of $\AL$.
In the symmetric gauge the same MPS is given by $\As = X^{-1}\AL X$, which is reflection symmetric and whose transfer matrix has fixed point $X^2$ on both sides.
In this gauge $X$ and $\As$ are exactly the corner and edge tensor of the corresponding CTMRG environment.
We define the fixed-point equations that serve as the basis of the Newton method as the residual of the pulling-through equation of Ref.~\onlinecite{Hodgkiss2026},\begin{align}
   F(\AL,X,\lambda)\equiv \AlternativeFixedPointEq{1} - \lambda \,\cdot\, \AlternativeFixedPointEq{2}.
    \label{eq:pt_root}
\end{align}
Its variables are $x = (\AL,X,\lambda)$, where $\lambda$ represents the network value per site.
The optimal boundary MPS approximation to the leading transfer matrix eigenvector, which we call the \emph{fixed point}, satisfies $F(\AL,X,\lambda)=0$ together with the normalization $\tr X^4=1$.

Conventional contraction algorithms such as CTMRG, VUMPS and pulling through are iterative methods that sequentially update the boundary as $(\AL^{(k+1)}, X^{(k+1)}, \lambda^{(k+1)})\leftarrow f(\AL^{(k)}, X^{(k)}, \lambda^{(k)})$ through their respective iterations $f$.
Each of these flavors of fixed-point iteration converges asymptotically linearly to the dominant fixed point, which satisfies \cref{eq:pt_root}, according to their own characteristic rate $r<1$ dictated by the Jacobian of $f$.
In this work we solve the fixed-point equation \cref{eq:pt_root} directly using \cref{eq:newton} to find the root with the largest $\lambda$, instead of iterating towards it with a heuristic update $f$.
When solving \cref{eq:newton}, we reduce the Jacobian $J = \frac{dF}{dx}$ to a square operator by projecting the left null space out exactly as in Ref.~\onlinecite{Hodgkiss2026}.
The remaining rows are $F_Q=\ALp{}^T F\,X$, $F_X=\sym(\AL^T F\,X)$ and $F_n=\tfrac14(\tr X^4-1)$, with $F$ reshaped as a $\chi d\times\chi$ matrix and $\sym$ the projection onto the subspace of $\chi\times\chi$ symmetric matrices.
In this form, $J$ acts on a vector $(\dd Q, \dd X, \dd\lambda)$, where the $(d-1)\chi\times\chi$ matrix $\dd Q$ parametrizes a variation of the isometry as $\dd \AL = \ALp\,\dd Q$, with $\ALp$ the orthogonal complement of $\AL$.
Applying $J$ to a vector costs $O(\chi^3d^2+\chi^2d^4)$, or $O(\chi^3D^4+\chi^2D^6)$ for a PEPS double layer.

\paragraph{The retraction.}
A crucial ingredient for the Newton step is a retraction that maps the updated boundary back onto the manifold of reflection-symmetric boundary MPS while agreeing with the Newton step to linear order.
Updating $\AL$ and $X$ separately would break their compatibility, i.e.\ $X^4$ would no longer be the correct fixed point of the $\AL$ transfer matrix.
Instead we use $\Delta\AL$ and $\Delta X$ to update the symmetric gauge boundary as $\As'=\As+\Delta\As$ with $\Delta\As=\sym(X^{-1}(\Delta\AL\,X+\AL\,\Delta X-\Delta X\,\As))$, with $\sym$ acting on each of the $d$ matrices of an MPS tensor, and recompute $\AL$ and $X$ exactly as its canonical form, with the signs of $X$ taken from the current iteration.
This is a $C_{4v}$-symmetric retraction that keeps $\AL$ an exact left isometry and $X$ symmetric and exactly compatible with it.

\paragraph{The preconditioner.}
The linear system \cref{eq:newton} is ill-conditioned because $J$ contains two small scales: one arising from the finite-$\chi$ truncation of the boundary MPS, and the other from the boundary MPS approaching criticality.
We split $J=J_0+J_1$, where $J_0$ keeps the terms that set the small scales of $J$ and can be inverted cheaply, and precondition with $P=J_0$.
Our choice of $J_0$ takes the form
\begin{equation}
\BAextrarowheight=3pt
J_0=
\begin{blockarray}{r@{\hspace{10pt}}c@{\hspace{14pt}}c@{\hspace{14pt}}c}
  & \scriptstyle \dd Q & \scriptstyle \dd X & \scriptstyle \dd\lambda \\
  \begin{block}{r@{\hspace{10pt}}(c@{\hspace{14pt}}c@{\hspace{14pt}}c)}
    \scriptstyle F_Q & \;\mathcal L & \mathcal B & 0\; \\
    \scriptstyle F_X & \;0 & \mathcal C & -X^{3}\; \\
    \scriptstyle F_n & \;0 & \tr(X^{3}\,\cdot\,) & 0\; \\
  \end{block}
\end{blockarray}\,.
\label{eq:J0}
\end{equation}
The Sylvester block $\mathcal L$ carries the truncation scale and the corner block $\mathcal C$ the correlation length scale, as we show below.
With this choice of a block-upper-triangular $J_0$, $J_0^{-1}$ can be applied block by block through back substitution.
The terms of $J$ that we leave out of $J_0$ either vanish at the fixed point of \cref{eq:pt_root}, or remain finite there but do not set the small scales, and are left entirely to the GMRES linear solve.

\paragraph{Ill-conditioning of type i.}
The first small scale is set by the Sylvester block $\mathcal L$, which carries the most singular directions of the $(1,1)$ block of $J$.
Since the other terms in the $(1,1)$ block are finite but not singular, we leave them out of $J_0$.
The action of the Sylvester block is given by
\begin{equation}
\mathcal L(\dd Q)=K\,\dd Q-\lambda\,\dd Q\,X 
\label{eq:sylvester}
\end{equation}
where $K$ is the enlarged corner term $\mathcal M$ projected onto the discarded MPS subspace,
\begin{align}
    \mathcal M =\CornerNormM{1}, \qquad K \equiv \Precond{1}.
\end{align}
At the fixed point the $\chi$ dominant eigenvectors of $\mathcal M$ span $\AL$'s column space with eigenvalues
$\lambda x_j$, with $x_j$ the eigenvalues of $X$, while the eigenvalues $\kappa_i$ of $K$ correspond to the Schmidt
vectors that a larger bond dimension would retain.
In the eigenbases of $K$ and $X$, $\mathcal L$ is diagonal with eigenvalues $\kappa_i-\lambda x_j$, so its conditioning is set by the truncation gap
\begin{equation}
\Delta=\lambda\min_j|x_j|-\max_i|\kappa_i|,\qquad |\kappa_i-\lambda x_j|\ge\Delta,
\label{eq:gap}
\end{equation}
between kept and discarded directions, which closes whenever the bond dimension cuts through a multiplet in the Schmidt spectrum.
The enlarged corner also gives the coupling to $\dd X$, $\mathcal B(\dd X)=\lambda\,\ALp{}^T\bigl[(\dd X\,X^{-1}\otimes 1)\AL\bigr]X^{3}$, which keeps part of the $(1,2)$ block of $J$.

The bond dimension is therefore not an entirely free parameter.
A multiplet of the corner spectrum must never be split, so $\chi$ should be placed at the largest relative gap of the sorted moduli of the eigenvalues of $\mathcal M$ within an acceptable window, and $\Delta$ must be monitored during a variational optimization, which tends to close the gap at a fixed cut.

\paragraph{Ill-conditioning of type ii.}
The corner block $\mathcal{C}$ carries the second small scale.
Differentiating \cref{eq:pt_root} with respect to $X$ and dropping the discarded part $K$ of $\mathcal M$, we arrive at the expression
\begin{equation}
     \mathcal C(\dd X) = -\lambda \, \sym\left(\CornerBlock\right)
    \label{eq:CornerBlock}
\end{equation}
where $\mathbb{E}$ is the transfer matrix of $\AL$.
Neglecting the contribution arising from $K$ is motivated by considering the theoretical limit of infinite bond dimension, where $K$ becomes zero and the $(2, 2)$ block of $J$ approaches $\mathcal{C}$.
In practice, we observe that the corresponding approximation error does not significantly contribute to the conditioning of the problem, so we leave it to the outer GMRES solve.

The structure of $\mathcal C$ explains why the problem becomes ill-conditioned at criticality, and why fixed-point iterations slow down there.
As the correlation length $\xi$ grows, the gap of $\mathbb{E}$ shrinks so that $\mathbb{E}-\mathbb{1}$ becomes increasingly singular and therefore the map $\mathcal{C}$ has a conditioning that grows like the square of the condition number of $\mathbb{E}-\mathbb{1}$.

\begin{figure*}[t]
\centering
\figinc{\textwidth}{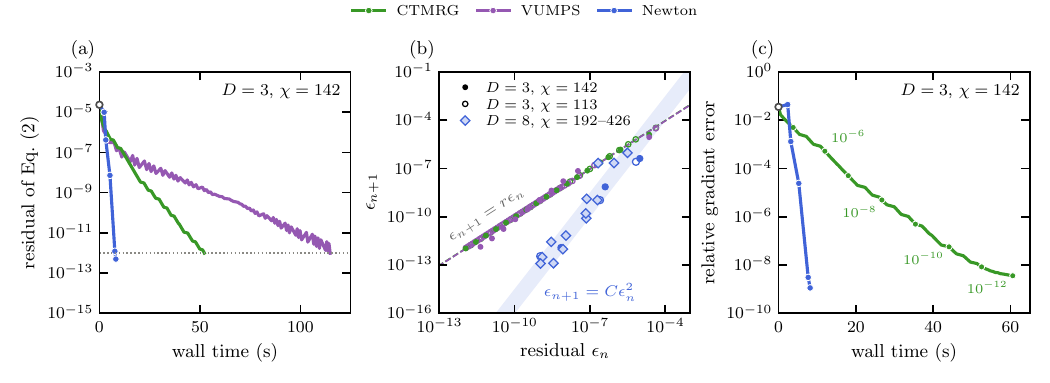}
\caption{PEPS double layers. (a) Residual of \cref{eq:pt_root} versus wall time for an optimized $D=3$ Heisenberg PEPS ($d=9$) at $\chi=142$, from a common start (open circle). (b) Consecutive residuals $\epsilon_{n+1}$ versus $\epsilon_n$. Fixed-point iterations converge linearly (dashed, fitted rates $r$), Newton quadratically (band, $10$--$90\%$ of the measured $C$). Steps limited by the noise floor are omitted. (c) Relative error of the energy gradient versus contraction wall time, for CTMRG stopped at the indicated tolerances on the corner singular-value distance and for Newton from the common start of (a).}
\label{fig:peps}
\end{figure*}

\paragraph{Applying the preconditioner.}
We apply $J_0^{-1}$ by back substitution, starting from the corner block, which we solve jointly for $\dd X$ and $\dd\lambda$ together with its $-X^3$ column and the normalization row.
The $X^2$ component of the corner rows fixes $\dd\lambda$, the two factors $\mathbb{E}-\mathbb{1}$ of $\mathcal C$ are then inverted separately on the complement of $X^2$, with the multiplications by $X$ between them applied in the eigenbasis of $X$, and the normalization row fixes the component of $\dd X$ along $X$.
We work in symmetric gauge, where the transfer matrix $\mathbb{E}_{\As}$ is Hermitian, so that each factor can be inverted with the conjugate gradient method, which is both cheaper and more numerically stable than a general Krylov solver.
Since the same factors are inverted for many right-hand sides, within one Newton step and from one step to the next, we use deflated conjugate gradient~\cite{Stathopoulos2010} and reuse the deflation vectors between solves.
Once $\dd X$ is known, we determine the leading discarded eigenvalues $\kappa_i$ of $K$ and their eigenvectors, either by a full dense eigenvalue decomposition for small $d$ or by a sparse block Lanczos solve~\cite{Golub1977}.
When expressed in the eigenbases of $K$ and $X$, the Sylvester block $\mathcal{L}$ is diagonal on this subspace and can be inverted exactly.
On the rest of the discarded subspace, we neglect $\kappa_i$ and leave the remaining error to the outer GMRES solve.
Applying $J_0^{-1}$ becomes more expensive as the bond dimension and the correlation length grow, through the eigenvalue problem for $K$ and the number of conjugate gradient iterations.
However, since the number of Newton steps depends only weakly on either, the wall time of Newton's method exhibits a more favorable scaling than that of fixed-point iterations, as demonstrated in \cref{fig:ice}.

\paragraph{Results.}
We compare Newton's method with CTMRG in its eigenvalue-based form~\cite{Nishino1996,Orus2009} and with VUMPS~\cite{ZaunerStauber2018}.
We use the CTMRG and VUMPS implementations of PEPSKit.jl~\cite{Brehmer2026} and MPSKit.jl~\cite{Devos2026}, with their default settings.
All methods are run from a common starting point obtained with CTMRG, end on the same fixed point, and are compared in wall time using the same hardware and threading settings.

\emph{Critical six-vertex model.}
As a first case we study the critical six-vertex model at the ice point, which has an exactly known free energy~\cite{Lieb1967}.
We contract its partition function network along a ladder of increasing $\chi$, each chosen in a gap of the corner spectrum and started from the fixed point at the previous one, grown by a single CTMRG step. 
At every rung we run CTMRG up to the first point from which Newton converges smoothly and hand over there.
Newton and CTMRG are counted from this hand-over, VUMPS from the iteration at which it first reaches the same residual.
The hand-over comes at residuals of \cref{eq:pt_root} around $10^{-5}$ for $\chi\leq215$ and around $10^{-7}$ for $\chi\geq276$, corresponding to moderately converged CTMRG runs with a corner singular-value distance up to $10^{-4}$ and $10^{-6}$, respectively.
As $\chi$ grows from $21$ to $512$, the boundary correlation length grows from $\xi=69$ to $3825$, and the number of iterations CTMRG and VUMPS need from the hand-over to a residual of $10^{-12}$ grows as $\xi^{0.92}$ and $\xi^{0.57}$, while Newton needs three to six steps at every $\chi$ [\cref{fig:ice}(a)].
Although each Newton step becomes more expensive with $\chi$, Newton is $3$ to $46$ times faster than CTMRG and $8$ to $43$ times faster than VUMPS, with the largest gains at the largest $\xi$ [\cref{fig:ice}(b)].
The error of the converged free energy with respect to Lieb's value falls from $4\times10^{-6}$ per vertex at $\chi=21$ to $1.4\times10^{-9}$ at $\chi=512$, approximately as $\xi^{-2}$ [\cref{fig:ice}(c)].
Starting every $\chi$ from the previous fixed point cuts the CTMRG iterations before the hand-over, so that the entire ladder takes less time than a single cold-started contraction at $\chi=512$.
From cold starts, CTMRG followed by Newton still beats CTMRG and VUMPS alone, but by a smaller margin [inset of \cref{fig:ice}(b)].
Besides their natural use in studies of finite-entanglement scaling, such warm-started ladders are thus a practical tool for accelerating large-$\chi$ contractions.

\emph{PEPS.}
We next contract the double layer of an optimized $D=3$ PEPS for the Heisenberg antiferromagnet ($d=9$) at $\chi=142$, where $\xi\approx15$.
From a common start at a residual of \cref{eq:pt_root} of $2.3\times10^{-5}$, Newton converges quadratically and reaches $10^{-12}$ in five steps, while CTMRG and VUMPS converge linearly at similar rates per iteration [\cref{fig:peps}(a,b)].
The same quadratic convergence was demonstrated for a $D=8$ PEPS ($d=64$) at $\chi=192$ to $426$ [\cref{fig:peps}(b)].
The errors of local expectation values and of the gradient are measured to be both linear in the residual, with different prefactors, so that Newton's quadratic convergence carries over to both.
Since the energy gradient drives the variational optimization of the PEPS, this is where fast convergence matters most.
In terms of contraction time, Newton reaches a gradient accuracy of $10^{-9}$ seven times faster than a fully converged CTMRG contraction [\cref{fig:peps}(c)].
Used as the boundary solver of a variational optimization~\cite{Hodgkiss2026,Burgelman2026}, Newton pulling-through brings a $D=8$ PEPS for the Heisenberg antiferromagnet to an energy per site $e=-0.6694376451$ at $\chi=1028$, within $6.3\times10^{-6}$ (relative) of quantum Monte Carlo~\cite{Sandvik2026}.

\paragraph{Discussion and outlook.}
For more than three decades, the contraction of infinite two-dimensional tensor networks has relied on fixed-point iterations, which converge linearly.
Newton pulling-through breaks with this tradition.
To our knowledge, it is the first quadratically convergent alternative.
Its advantage grows exactly where it is needed most, with the correlation length.
Near criticality the wall time of CTMRG grows much faster than that of Newton's method, which needs only a handful of steps throughout and is more than an order of magnitude faster at the longest correlation lengths studied.
Newton's method thus removes the convergence error at little cost, so that observables and gradients carry only the truncation error of the finite bond dimension.
This is precisely what extrapolations in the bond dimension, studies of critical systems and the final stages of variational PEPS optimizations require.
Besides accelerating the linear solves, the preconditioner also shows that the conditioning of the boundary problem is set by the truncation gap.
This gives a simple practical rule for choosing the bond dimension, which should lie in a gap of the corner spectrum.

Newton's method converges only from a starting point close enough to the fixed point, and reliably determining a suitable hand-over in advance needs further work.
All results here are for real networks with $C_{4v}$ symmetry.
A logical next step is to apply the ingredients of the method, such as the spectral inverse of the Sylvester block and the corner block of \cref{eq:CornerBlock}, to the fixed-point equations of CTMRG and boundary MPS algorithms for larger unit cells and transfer matrices without $C_{4v}$ symmetry.
Indeed, it has already been demonstrated that the same preconditioners can be used to accelerate the gradient computation in PEPS optimization algorithms~\cite{Burgelman2026}.
A similar method could possibly also be constructed for one-dimensional quantum Hamiltonians.
We believe quadratically convergent contraction can become a valuable tool for tensor network simulations.

\begin{acknowledgments}
L.B.\ is supported by a junior postdoctoral fellowship of the Research Foundation Flanders (FWO) (Grant No.~12A2G27N).
M.P.Z.\ is supported by the U.S. Department of Energy, Office of Science, Basic Energy Sciences, under Early Career Award No.~DE-SC0022716.
J.H.\ is supported by the European Union through the European Research Council (ERC, GaMaTeN, Grant No.~101125822).
F.V.\ acknowledges funding from the UKRI grant EP/Z003342/1, BOFGOA (Grant No. BOF23/GOA/021) and IBOF (Grant No.
IBOF23/064).
\end{acknowledgments}

\bibliography{references}

\end{document}

%% file: tikz.tex
\newcommand{\sss}{\scriptstyle}

\newcommand{\circleNode}[3]{
  \draw [fill = white] (#1,#2) circle (.33);
  \node at (#1,#2) {${\sss #3}$};
}

\newcommand{\triangleRightNode}[3]{
  \draw [fill = white] ($(#1,#2)+(0.2,0.3)$) -- ($(#1,#2)+(-0.3,0.3)$) -- ($(#1,#2)+(-0.3,-0.3)$) -- ($(#1,#2)+(0.2,-0.3)$) -- ($(#1,#2)+(0.3,0)$) -- cycle;
  \node at (#1,#2) {${\sss #3}$};
}

\newcommand{\triangleUpNode}[3]{
  \draw [fill = white] ($(#1,#2)+(-0.3,0.2)$) -- ($(#1,#2)+(-0.3,-0.3)$) -- ($(#1,#2)+(0.3,-0.3)$) -- ($(#1,#2)+(0.3,0.2)$) -- ($(#1,#2)+(0,0.3)$) -- cycle;
  \node at (#1,#2) {${\sss #3}$};
}

\newcommand{\squareNode}[3]{
  \draw [fill = white] ($(#1,#2)+(0.3,0.3)$) -- ($(#1,#2)+(-0.3,0.3)$) -- ($(#1,#2)+(-0.3,-0.3)$) -- ($(#1,#2)+(0.3,-0.3)$) -- cycle;
  \node at (#1,#2) {${\sss #3}$};
}

\newcommand{\opNode}[3]{
  \draw [fill = white] ($(#1,#2)+(-0.34,0.82)$) rectangle ($(#1,#2)+(0.34,-0.82)$);
  \node at (#1,#2) {${\sss #3}$};
}

\newcommand{\AlternativeFixedPointEq}[1]{
  \begin{tikzpicture}[baseline={([yshift=-.55ex]current bounding box.center)}]
    \ifthenelse{#1=1}{
      \draw (0,-1) -- (0,1);
      \draw (-1,0) -- (1.55,0);
      \draw (1,1) -- (1.55,1);
      \draw (1,-1) -- (1.55,-1);
      \draw (-1, 1) -- (0,1);
      \draw (0,1) -- (1,1);
      \draw (-1, -1) -- (-1,0);
      \draw (-1,0) -- (-1,1);
      \draw (-1, -1) -- (0,-1);
      \draw (0,-1) -- (1,-1);
      \circleNode{0}{0}{T}
      \triangleRightNode{0}{1}{A_L}
      \triangleUpNode{-1}{0}{A_L}
      \triangleRightNode{0}{-1}{A_L}
      \circleNode{-1}{1}{X}
      \circleNode{-1}{-1}{X^{-1}}
      \circleNode{1}{1}{X}
      \circleNode{1}{-1}{X}
    }{}
    \ifthenelse{#1=2}{
      \draw (-1,1) -- (-.25,1);
      \draw (-1,0) -- (-.25,0);
      \draw (-1,0) -- (-1,1);
      \draw[rounded corners = 5pt] (-1,0) -- (-1,-1) -- (-.25,-1);
      \circleNode{-1}{1}{X^2}
      \triangleUpNode{-1}{0}{A_L}
      \phantom{\circleNode{-1}{-1}{}}
    }{}
  \end{tikzpicture}
}

\newcommand{\Precond}[1]{
  \begin{tikzpicture}[baseline={([yshift=-.55ex]current bounding box.center)}]
    \ifthenelse{#1=1}{
      \draw (0,-1) -- (0,1);
      \draw (-1,0) -- (1,0);
      \draw (1,-1) -- (1,-1);
      \draw (-1,-1) -- (1,-1);
      \draw (1,-1) -- (1,0);
      \draw (-1,-1) -- (-1,0);
      \draw (-1,0) -- (-1,1);
      \draw (-1,1) -- (0,1);
      \draw (0,1) -- (.5,1);
      \draw[rounded corners= 2pt, double, double distance=1.5pt] (0,1) -- (0.5,1)-- (0.5,1.2 5);
      \draw[rounded corners= 2pt, double, double distance=1.5pt] (1,0) -- (1,.5)-- (1.25,.5);
      \circleNode{0}{0}{T}
      \triangleUpNode{-1}{0}{A_L}
      \triangleRightNode{0}{1}{A_L^{\perp }}
      \triangleRightNode{0}{-1}{A_L}
      \triangleUpNode{1}{0}{A_L^{\perp }}
      \circleNode{-1}{-1}{X^{-1}}
      \circleNode{1}{-1}{X}
      \circleNode{-1}{1}{X}
    }{}
    \ifthenelse{#1=2}{
      \draw[rounded corners= 2pt, double, double distance=1.5pt] (-0.5,0) -- (0.5,0);
      \squareNode{0}{0}{K}
    }{}
  \end{tikzpicture}
}

\newcommand{\CornerNormM}[1]{
  \begin{tikzpicture}[baseline={([yshift=-.55ex]current bounding box.center)}]
    \ifthenelse{#1=1}{
      \draw (0,.75) -- (0,-1);
      \draw (-1,0) -- (.75,0);
      \draw (1,-1) -- (1,-1);
      \draw (1,1) -- (1,1);
      \draw (-1,.75) -- (-1,0);
      \draw (-1,0) -- (-1,-1);
      \draw (-1,-1) -- (0,-1);
      \draw (0,-1) -- (.75,-1);
      \circleNode{0}{0}{T}
      \triangleUpNode{-1}{0}{A_L}
      \triangleRightNode{0}{-1}{A_L}
      \circleNode{-1}{-1}{X^{-1}}
    }{}
  \end{tikzpicture}
}

\newcommand{\CornerBlock}{%
  \begin{tikzpicture}[baseline={([yshift=-.55ex]current bounding box.center)}]
    \def\ry{0.55}
    \path (-0.5,0);
    \draw[rounded corners=5pt] (4.6,\ry) -- (0,\ry) -- (0,-\ry) -- (4.6,-\ry);
    \circleNode{0}{0}{\dd X}
    \circleNode{0.72}{-\ry}{X^{-1}}
    \opNode{1.54}{0}{\mathbb{E}-\mathbb{1}}
    \circleNode{2.40}{\ry}{X^{-1}}
    \circleNode{2.40}{-\ry}{X}
    \opNode{3.26}{0}{\mathbb{E}-\mathbb{1}}
    \circleNode{3.98}{\ry}{X^3}
  \end{tikzpicture}%
}

%% file: references.bib
@article{White1992,
  author  = {White, Steven R.},
  title   = {Density matrix formulation for quantum renormalization groups},
  journal = {Phys. Rev. Lett.},
  volume  = {69},
  number  = {19},
  pages   = {2863--2866},
  year    = {1992},
  doi     = {10.1103/PhysRevLett.69.2863}
}

@article{Schollwock2011,
  author  = {Schollw{\"o}ck, Ulrich},
  title   = {The density-matrix renormalization group in the age of matrix product states},
  journal = {Ann. Phys.},
  volume  = {326},
  number  = {1},
  pages   = {96--192},
  year    = {2011},
  doi     = {10.1016/j.aop.2010.09.012}
}

@article{Haegeman2017,
  author  = {Haegeman, Jutho and Verstraete, Frank},
  title   = {Diagonalizing transfer matrices and matrix product operators: {A} medley of exact and computational methods},
  journal = {Annu. Rev. Condens. Matter Phys.},
  volume  = {8},
  pages   = {355--406},
  year    = {2017},
  doi     = {10.1146/annurev-conmatphys-031016-025507}
}

@misc{Verstraete2004,
  author        = {Verstraete, Frank and Cirac, J. Ignacio},
  title         = {Renormalization algorithms for quantum-many body systems in two and higher dimensions},
  eprint        = {cond-mat/0407066},
  archivePrefix = {arXiv},
  year          = {2004}
}

@article{Vanderstraeten2016,
  author  = {Vanderstraeten, Laurens and Haegeman, Jutho and Corboz, Philippe and Verstraete, Frank},
  title   = {Gradient methods for variational optimization of projected entangled-pair states},
  journal = {Phys. Rev. B},
  volume  = {94},
  number  = {15},
  pages   = {155123},
  year    = {2016},
  doi     = {10.1103/PhysRevB.94.155123}
}

@article{Corboz2016,
  author  = {Corboz, Philippe},
  title   = {Variational optimization with infinite projected entangled-pair states},
  journal = {Phys. Rev. B},
  volume  = {94},
  number  = {3},
  pages   = {035133},
  year    = {2016},
  doi     = {10.1103/PhysRevB.94.035133}
}

@article{Liao2019,
  author  = {Liao, Hai-Jun and Liu, Jin-Guo and Wang, Lei and Xiang, Tao},
  title   = {Differentiable programming tensor networks},
  journal = {Phys. Rev. X},
  volume  = {9},
  number  = {3},
  pages   = {031041},
  year    = {2019},
  doi     = {10.1103/PhysRevX.9.031041}
}

@misc{Burgelman2026,
  author        = {Burgelman, Lander and Francuz, Anna and Brehmer, Paul and Devos, Lukas and Haegeman, Jutho and Verstraete, Frank and Vanhecke, Bram},
  title         = {Implicit differentiation of tensor network algorithms},
  eprint        = {2607.15030},
  archivePrefix = {arXiv},
  year          = {2026}
}

@misc{McCulloch2008,
  author        = {McCulloch, Ian P.},
  title         = {Infinite size density matrix renormalization group, revisited},
  eprint        = {0804.2509},
  archivePrefix = {arXiv},
  year          = {2008}
}

@article{ZaunerStauber2018,
  author  = {Zauner-Stauber, Valentin and Vanderstraeten, Laurens and Fishman, Matthew T. and Verstraete, Frank and Haegeman, Jutho},
  title   = {Variational optimization algorithms for uniform matrix product states},
  journal = {Phys. Rev. B},
  volume  = {97},
  number  = {4},
  pages   = {045145},
  year    = {2018},
  doi     = {10.1103/PhysRevB.97.045145}
}

@article{Fishman2018,
  author  = {Fishman, Matthew T. and Vanderstraeten, Laurens and Zauner-Stauber, Valentin and Haegeman, Jutho and Verstraete, Frank},
  title   = {Faster methods for contracting infinite two-dimensional tensor networks},
  journal = {Phys. Rev. B},
  volume  = {98},
  number  = {23},
  pages   = {235148},
  year    = {2018},
  doi     = {10.1103/PhysRevB.98.235148}
}

@article{Nishino1996,
  author  = {Nishino, Tomotoshi and Okunishi, Kouichi},
  title   = {Corner transfer matrix renormalization group method},
  journal = {J. Phys. Soc. Jpn.},
  volume  = {65},
  number  = {4},
  pages   = {891--894},
  year    = {1996},
  doi     = {10.1143/JPSJ.65.891}
}

@article{Orus2009,
  author  = {Or{\'u}s, Rom{\'a}n and Vidal, Guifr{\'e}},
  title   = {Simulation of two-dimensional quantum systems on an infinite lattice revisited: {C}orner transfer matrix for tensor contraction},
  journal = {Phys. Rev. B},
  volume  = {80},
  number  = {9},
  pages   = {094403},
  year    = {2009},
  doi     = {10.1103/PhysRevB.80.094403}
}

@misc{Hodgkiss2026,
  author        = {Hodgkiss, Luke and Lootens, Laurens and Ueda, Atsushi and Vanhecke, Bram and Verstraete, Frank},
  title         = {On the origin of finite entanglement scaling},
  eprint        = {2607.15124},
  archivePrefix = {arXiv},
  year          = {2026}
}

@misc{Woolls2026,
  author        = {Woolls, Gabriel and Jahanbani, Shahin and Pashikanti, Adarsh and Fishman, Matthew T. and Tindall, Joseph and Zaletel, Michael P.},
  title         = {Matrix product belief propagation},
  eprint        = {2609.05598},
  archivePrefix = {arXiv},
  year          = {2026}
}

@article{Hauru2021,
  author  = {Hauru, Markus and Van Damme, Maarten and Haegeman, Jutho},
  title   = {Riemannian optimization of isometric tensor networks},
  journal = {SciPost Phys.},
  volume  = {10},
  number  = {2},
  pages   = {040},
  year    = {2021},
  doi     = {10.21468/SciPostPhys.10.2.040}
}

@incollection{Golub1977,
  author    = {Golub, Gene H. and Underwood, Richard},
  title     = {The block {L}anczos method for computing eigenvalues},
  booktitle = {Mathematical Software {III}},
  editor    = {Rice, John R.},
  publisher = {Academic Press},
  address   = {New York},
  pages     = {361--377},
  year      = {1977}
}

@article{Lieb1967,
  author  = {Lieb, Elliott H.},
  title   = {Exact solution of the problem of the entropy of two-dimensional ice},
  journal = {Phys. Rev. Lett.},
  volume  = {18},
  number  = {17},
  pages   = {692--694},
  year    = {1967},
  doi     = {10.1103/PhysRevLett.18.692}
}

@article{Sandvik2026,
  author        = {Sandvik, Anders W.},
  title         = {High-precision ground state parameters of the two-dimensional spin-1/2 {H}eisenberg model on the square lattice},
  journal       = {J. Stat. Mech.},
  volume        = {2026},
  number        = {4},
  pages         = {043101},
  year          = {2026},
  doi           = {10.1088/1742-5468/ae4f80},
  eprint        = {2601.20189},
  archivePrefix = {arXiv}
}

@article{Stathopoulos2010,
  author  = {Stathopoulos, Andreas and Orginos, Kostas},
  title   = {Computing and deflating eigenvalues while solving multiple right hand side linear systems in quantum chromodynamics},
  journal = {SIAM J. Sci. Comput.},
  volume  = {32},
  number  = {1},
  pages   = {439--462},
  year    = {2010},
  doi     = {10.1137/080725532},
  eprint  = {0707.0131},
  archivePrefix = {arXiv}
}

@misc{Brehmer2026,
  author        = {Brehmer, Paul and Burgelman, Lander and Yue, Zheng-Yuan and Fedorovich, Gleb and Haegeman, Jutho and Devos, Lukas},
  title         = {{PEPSKit.jl}: A {Julia} package for projected entangled-pair state simulations},
  eprint        = {2605.19960},
  archivePrefix = {arXiv},
  year          = {2026}
}

@misc{Devos2026,
  author       = {Devos, Lukas and Van Damme, Maarten and Haegeman, Jutho},
  howpublished = {{MPSKit}, Zenodo, \href{https://doi.org/10.5281/zenodo.10654900}{doi:10.5281/zenodo.10654900}},
  year         = {2026}
}
